\PassOptionsToPackage{unicode}{hyperref}
\PassOptionsToPackage{hyphens}{url}
\PassOptionsToPackage{dvipsnames,svgnames,x11names}{xcolor}
\documentclass[
  11pt,
]{article}
\usepackage{xcolor}
\usepackage{amsmath,amssymb}
\usepackage{iftex}
\ifPDFTeX
  \usepackage[T1]{fontenc}
  \usepackage[utf8]{inputenc}
  \usepackage{textcomp} 
\else 
  \usepackage{unicode-math} 
  \defaultfontfeatures{Scale=MatchLowercase}
  \defaultfontfeatures[\rmfamily]{Ligatures=TeX,Scale=1}
\fi
\usepackage{lmodern}
\ifPDFTeX\else
\fi
\IfFileExists{upquote.sty}{\usepackage{upquote}}{}
\IfFileExists{microtype.sty}{
  \usepackage[]{microtype}
  \UseMicrotypeSet[protrusion]{basicmath} 
}{}
\makeatletter
\@ifundefined{KOMAClassName}{
  \IfFileExists{parskip.sty}{%
    \usepackage{parskip}
  }{
    \setlength{\parindent}{0pt}
    \setlength{\parskip}{6pt plus 2pt minus 1pt}}
}{
  \KOMAoptions{parskip=half}}
\makeatother
\usepackage{longtable,booktabs,array}
\usepackage{caption}
\usepackage{calc} 
\usepackage{etoolbox}
\makeatletter
\patchcmd\longtable{\par}{\if@noskipsec\mbox{}\fi\par}{}{}
\makeatother
\IfFileExists{footnotehyper.sty}{\usepackage{footnotehyper}}{\usepackage{footnote}}
\makesavenoteenv{longtable}
\NewDocumentCommand\citeproctext{}{}
\NewDocumentCommand\citeproc{mm}{%
  \begingroup\def\citeproctext{#2}\cite{#1}\endgroup}
\makeatletter
 \let\@cite@ofmt\@firstofone
 \def\@biblabel#1{}
 \def\@cite#1#2{{#1\if@tempswa , #2\fi}}
\makeatother
\newlength{\cslhangindent}
\newlength{\csllabelwidth}
\newenvironment{CSLReferences}[2] 
 {\begin{list}{}{%
  \setlength{\itemindent}{0pt}
  \setlength{\leftmargin}{0pt}
  \setlength{\parsep}{0pt}
  \ifodd #1
   \setlength{\leftmargin}{\cslhangindent}
   \setlength{\itemindent}{-1\cslhangindent}
  \fi
  \setlength{\itemsep}{#2\baselineskip}}}
 {\end{list}}
\usepackage{calc}

\usepackage{preprint}
\usepackage{booktabs,array,longtable}
\usepackage{graphicx}
\usepackage{pdflscape}  
\usepackage{url}
\makeatletter
\expandafter\def\expandafter\UrlBreaks\expandafter{\UrlBreaks\do\a\do\b\do\c\do\d\do\e\do\f\do\g\do\h\do\i\do\j\do\k\do\l\do\m\do\n\do\o\do\p\do\q\do\r\do\s\do\t\do\u\do\v\do\w\do\x\do\y\do\z\do\0\do\1\do\2\do\3\do\4\do\5\do\6\do\7\do\8\do\9}
\makeatother
\usepackage{xcolor}

\definecolor{linkblue}{HTML}{1D4EA8}
\AtBeginDocument{\hypersetup{linkcolor=linkblue,citecolor=linkblue,urlcolor=linkblue}}
\usepackage{bookmark}
\IfFileExists{xurl.sty}{\usepackage{xurl}}{} 
\makeatletter
\@ifundefined{xmpquote}{}{}
\makeatother
\hypersetup{
  pdftitle={The Politics of Verification in Frontier AI Governance},
  pdfauthor={Sophia Hatz~and Magnus Lundgren},
  colorlinks=true,
  linkcolor={Maroon},
  filecolor={Maroon},
  citecolor={Blue},
  urlcolor={Blue},
  pdfcreator={LaTeX via pandoc}}

\title{The Politics of Verification in Frontier AI
Governance\footnote{The supplementary material is available as ancillary
  files with the arXiv record of this paper.}}
\author{Sophia Hatz\footnote{Department of Peace and Conflict Research
  and Alva Myrdal Centre for Nuclear Disarmament, Uppsala University.}~and
Magnus Lundgren\footnote{Department of Political Science, University of
  Gothenburg, and Tokyo College, University of Tokyo.}}
\date{December 2026}

\begin{document}
\maketitle
\begin{abstract}
Verification is a key question in frontier AI governance: what
technologies and mechanisms can be applied to check compliance with
regulations or agreements on AI development and use? Recent research has
focused primarily on technical aspects of this question. In this paper,
we introduce a framework for understanding the politics of verification:
a broader set of questions spanning monitoring, judgement, response, and
strategic context. We apply this framework to a small selection of the literature on frontier AI verification to illustrate that current
proposals already make some assumptions, either explicitly or
implicitly, about these questions. Further research is needed on the political questions: what access will states and companies accept; what
authority would parties trust; what would make consequences for
non-compliance credible; what verification mechanisms match specific
cooperation problems? We suggest the literatures on arms control and
international cooperation as a starting point, with attention to
differences across domains.
\end{abstract}

\runningtitle{The Politics of Verification in Frontier AI Governance}

\section{Introduction}\label{introduction}

Proposals for the governance of Artificial Intelligence (AI) have been
floated by academics and research institutes since approximately 2018
(\citeproc{ref-Dafoe2018}{Dafoe 2018}). Since about 2023
(\citeproc{ref-Shavit2023}{Shavit 2023};
\citeproc{ref-Trager2023}{Trager et al. 2023}), there has been an
increased focus on the question of verification: what technologies and
mechanisms can be applied to check compliance with regulations or
agreements on AI development and use? In the years since, investment in
verification research and development has grown rapidly, including
philanthropic funding rounds for hardware-enabled mechanisms on AI chips
of up to 10 million US dollars
(\href{https://survivalandflourishing.fund/2024/flexhegs-application}{Survival
and Flourishing Fund 2024};
\href{https://www.longview.org/request-for-proposals-on-hardware-enabled-mechanisms-hems-for-ai-verification/}{Longview
Philanthropy 2025}). In tandem, a small literature on AI verification
has emerged.

This literature is largely focused on technical aspects of verification,
spanning cryptography, hardware security, and machine learning. Yet as
we learn from the research on arms control, the verification of
international agreements is also political. Verification addresses a
central obstacle to cooperation under anarchy, the fear that others will
cheat (\citeproc{ref-Axelrod1984}{Axelrod 1984};
\citeproc{ref-Keohane1984}{Keohane 1984}; \citeproc{ref-Oye1985}{Oye
1985}), and also raises questions of power and security. First,
verification involves a judgement of parties' compliance. The authority
to make that judgement is a form of power that parties contest and may
be reluctant to delegate (\citeproc{ref-Gallagher1997c}{Gallagher
1997b}; \citeproc{ref-Hawkins2006}{Hawkins et al. 2006}). Second,
verification requires parties to reveal information about their
capabilities. States concerned with relative gains may fear that what
the other side learns can be used against them
(\citeproc{ref-Grieco1988}{Grieco 1988}; \citeproc{ref-Coe2020}{Coe and
Vaynman 2020}). Any proposal on the verification of AI must deal
with political obstacles, processes and relationships.

In this paper, we introduce a framework for understanding the politics
of verification in AI governance, drawing on research on arms control
(\citeproc{ref-Krass1985}{Krass 1985};
\citeproc{ref-Gallagher1997c}{Gallagher 1997b};
\citeproc{ref-Meyer1984}{Meyer 1984}; \citeproc{ref-Coe2020}{Coe and
Vaynman 2020}) and international cooperation (\citeproc{ref-Oye1985}{Oye
1985}; \citeproc{ref-Koremenos2001}{Koremenos et al. 2001};
\citeproc{ref-Hawkins2006}{Hawkins et al. 2006}). We think of the
``politics of verification'' as a broader set of questions related to
monitoring (what the monitored party, the ``prover,'' must reveal),
judgement (who, as a ``verifier,'' has the authority to determine
compliance), response (what consequences follow non-compliance), and
strategic context (what cooperation problems to anticipate).

We apply these four sets of questions to a small selection of the
literature on frontier AI verification, to illustrate that current
proposals already make assumptions, either explicitly or implicitly,
about these questions. Specifically, we examine 20 policy-oriented
documents published between 2023 and 2026, covering AI verification in
the context of international agreements, domestic regulation, or hybrid
arrangements, selected purposively for specificity on the verification
mechanism. Our analysis combines systematic coding with a qualitative
reading of each text.

Assumptions are easiest to discern when it comes to questions about
monitoring: what information the prover should disclose, where that
information goes, and what access to the prover's hardware, facilities,
records or ongoing operations is required. The level of access tends to
be determined by what access detecting a violation requires, ranging
from third-party auditing and remote monitoring to embedded hardware and
continuous observation. On who judges and what response follows a
violation, in contrast, the documents tend to offer options and
examples, without taking a firm stance; the most technical documents do
not address these questions, and several of the broader reviews place
them outside their scope. On strategic context, assumptions are evident
in the motivation for verification in general, but we find no clear
connection between the cooperation problem a document describes and the
specific mechanism it proposes.

Taken together, our findings suggest several avenues for future research
on the politics of AI verification. A first question concerns the level
of access that states and firms are willing to accept, and the
conditions under which this tolerance may change. A second concerns the
institutional arrangements for judging compliance: which bodies could be
regarded as credible across geopolitical divides, how they would be
funded and their independence secured, and how commitments to carry out
consequences could be made credible. A third concerns matching
verification mechanisms to specific cooperation problems, and in
particular what different strategic settings require of a verification
regime. A fourth concerns conceptual development. The concepts we draw
on were developed for verification between states, and their application
to AI raises questions of its own, specifically as the capabilities to
be verified are held largely by private firms.

The remainder of the paper presents the framework, describes our method
of application, reports the findings, and concludes.

\section{A framework for the politics of
verification}\label{a-framework-for-the-politics-of-verification}

We use ``verification'' to mean the process by which one party comes to
have confidence that another is complying with commitments or rules.
Monitoring and detection are activities within that process, concerned
with gathering information and identifying anomalies in it
(\citeproc{ref-Gallagher1997c}{Gallagher 1997b, 167} n.~1;
\citeproc{ref-Meyer1984}{Meyer 1984, 112}). Evaluation refers to the
assessment of a model's properties and capabilities
(\citeproc{ref-Shevlane2023}{Shevlane et al. 2023}), which can supply
inputs to verification but has other purposes as well, such as tracking
capability progress. Third-party auditing is a specific form of
verification: it is rigorous, relies on deep access to non-public
information and it is conducted by a third party
(\citeproc{ref-Brundage2026}{Brundage et al. 2026}). More broadly,
verification could rely on self-reporting or lower levels of access. We
focus on the verification of ``frontier'' AI, defined as the most
capable models and systems (\citeproc{ref-Anderljung2023}{Anderljung et
al. 2023}).

To develop a framework for understanding the politics of verification in
AI governance, we draw on two bodies of research. The first is the
literature on verification in arms control, which has long treated
verification as a political problem. Since no verification system can
detect every violation, the design of verification reflects a political
judgement about acceptable risk (\citeproc{ref-Meyer1984}{Meyer 1984,
119}; \citeproc{ref-Krass1985}{Krass 1985, 145--47}). Such judgement
depends on the stakes of the agreement and the degree of distrust
between the parties (\citeproc{ref-Gallagher1997c}{Gallagher 1997b,
140}). The distinction in this literature between monitoring (the
collection of information) and verification (the judgement of
compliance) (\citeproc{ref-Meyer1984}{Meyer 1984, 112--13};
\citeproc{ref-Gallagher1997c}{Gallagher 1997b, 167} n.~1) informs the
first two questions of our framework (Table 1). More generally, we order
the questions of our framework by the sequence of monitoring, judgement
and response, from verification in arms control
(\citeproc{ref-Krass1985}{Krass 1985, 7--10}).

The second body of research concerns international cooperation and
institutional design. This literature explains why actors seek
verification in the first place, namely to reduce the risk of defection,
and how institutions can sustain cooperation by specifying responses to
non-compliance and making them credible
(\citeproc{ref-Keohane1984}{Keohane 1984}; \citeproc{ref-Oye1985}{Oye
1985}; \citeproc{ref-Koremenos2001}{Koremenos et al. 2001};
\citeproc{ref-Hawkins2006}{Hawkins et al. 2006}). It further informs the
third question, response, and the fourth: strategic context. The
resulting framework should not be read as a theoretical framework in the
strict sense, as our purpose is neither theory-testing nor
theory-building. Rather, it is a theoretically informed rubric that
structures our coding of the verification literature.

\begin{longtable}[]{@{}
  >{\raggedright\arraybackslash}p{(\linewidth - 4\tabcolsep) * \real{0.1319}}
  >{\raggedright\arraybackslash}p{(\linewidth - 4\tabcolsep) * \real{0.5495}}
  >{\raggedright\arraybackslash}p{(\linewidth - 4\tabcolsep) * \real{0.3187}}@{}}
\caption{Questions and sub-questions of the framework}\tabularnewline
\toprule\noalign{}
\begin{minipage}[b]{\linewidth}\raggedright
Question
\end{minipage} & \begin{minipage}[b]{\linewidth}\raggedright
Definition
\end{minipage} & \begin{minipage}[b]{\linewidth}\raggedright
Sub-questions
\end{minipage} \\
\midrule\noalign{}
\endfirsthead
\toprule\noalign{}
\begin{minipage}[b]{\linewidth}\raggedright
Question
\end{minipage} & \begin{minipage}[b]{\linewidth}\raggedright
Definition
\end{minipage} & \begin{minipage}[b]{\linewidth}\raggedright
Sub-questions
\end{minipage} \\
\midrule\noalign{}
\endhead
\bottomrule\noalign{}
\endlastfoot
Monitoring & The collection of information about the activities covered
by an agreement or rule & Disclosure; access level; distribution of
burden \\
Judgement & The process through which the collected information is used
to determine whether the monitored party is in compliance &
Institutional authority \\
Response & What happens when a party has been judged to be in
non-compliance & Response mechanism; decision authority; credibility
over time \\
Strategic context & The actors, their preferences, and the strategic
structure these generate & Actors; preferences; strategic structure \\
\end{longtable}

Note: The coding scheme in the supplementary material gives the wording and coding categories of each
sub-question.

The first question of the framework concerns \emph{monitoring,} which
refers to the collection of information about another party's activities
(\citeproc{ref-Krass1985}{Krass 1985, 7}; \citeproc{ref-Meyer1984}{Meyer
1984, 112}), which here means the activities specified in a proposed
agreement or rule. For our purposes, three sub-questions are
particularly relevant. To begin with, we assess what proposals say about
disclosure, referring to what scope and type of information the
monitored party must reveal, and to which monitoring agent. Next, we
consider the level of access that monitoring requires, to the monitored
party's hardware, facilities, records or ongoing operations. Higher
levels of access, such as continuous external observation, are more
intrusive, and come with higher costs in terms of material resources,
security, sovereignty or commercial secrecy
(\citeproc{ref-Vaynman2026}{Vaynman 2026, 57};
\citeproc{ref-Coe2020}{Coe and Vaynman 2020};
\citeproc{ref-Belfield2025}{Belfield 2025, 15}). Finally, we consider
the distribution of burden in monitoring costs, distinguishing
arrangements where they are symmetrically distributed across parties
from those where they are asymmetric.

The second question concerns \emph{judgement}, by which we mean the
process through which the collected information is used to determine
whether the monitored party is in compliance
(\citeproc{ref-Gallagher1997c}{Gallagher 1997b};
\citeproc{ref-Krass1985}{Krass 1985}; \citeproc{ref-Meyer1984}{Meyer
1984, 113}). We focus on how proposals define the institutional
authority that makes the compliance assessment and the independence with
which such assessments are made. Arrangements may involve less
independence, such as in self-assessment or peer review, or more
independence, including the involvement of an independent third party,
governmental agency or supranational authority. Generally speaking, this
variation reflects a tradeoff between autonomy and credibility, with
more independent compliance assessments facilitating greater credibility
but implying higher autonomy costs (\citeproc{ref-Hawkins2006}{Hawkins
et al. 2006}).

The third question, \emph{response}, concerns what happens when it has
been judged that a party is in non-compliance
(\citeproc{ref-Krass1985}{Krass 1985}). We focus on three sub-questions
along which proposed arrangements may vary. The first is the response
mechanism, which may vary from the less costly, such as publicisation of
information about the violation, to the more costly, such as the
imposition of penalties or sanctions. The second is decision authority,
the actor responsible for triggering the response mechanism, and whether
this process is technical and rules-based or informal and fundamentally
political. We also consider credibility mechanisms, i.e., whether there
is any institutional solution to ensure follow-through and to ``bind''
actors to implement agreed responses, which the IR literature views as a
possible solution to problems of credible commitment
(\citeproc{ref-Koremenos2001}{Koremenos et al. 2001};
\citeproc{ref-Downs1996}{Downs et al. 1996}).

The fourth question concerns the underlying \emph{strategic context,}
with three sub-questions: actors, preferences, and strategic structure.
Here, actors refers to the parties involved in the regulation or
agreement that requires verification. This may be states, private firms,
or both. The next sub-question, preferences, concerns what these actors
want, and why they may not comply with the agreement. Here, the
cooperation literature identifies several sources of non-compliance,
including the pursuit of unilateral advantage, security competition,
domestic political constraints, or limited institutional capacity to
implement commitments (e.g., \citeproc{ref-Oye1985}{Oye 1985};
\citeproc{ref-Chayes1995}{Chayes and Chayes 1995}). Combined, actors and
preferences generate a strategic structure. We draw inspiration from the
literature on cooperation and IR, which distinguishes among several
types of strategic structures or ``games,'' including coordination, in
which parties mainly need to settle on a common course of action;
assurance, in which parties prefer mutual cooperation but fear being
exploited; the prisoner's dilemma, in which each party gains from
defecting regardless of what the other does; and suasion, in which one
party prefers to cooperate regardless, while the other can gain by
free-riding unless induced to comply through linkage or side payments
(\citeproc{ref-Oye1985}{Oye 1985}; \citeproc{ref-Stein1982}{Stein 1982};
\citeproc{ref-Snidal1985}{Snidal 1985}; \citeproc{ref-Martin1992}{Martin
1992}; \citeproc{ref-Simmons2002}{Simmons and Martin 2002}). The
relevance in identifying these strategic structures lies in that they
help identify what verification arrangements can contribute. For
instance, coordination problems require little verification, since
compliance is easy to maintain, whereas structures that mirror the
prisoner's dilemma, where parties have strong incentive to defect,
require robust verification to promote compliance.

Throughout this paper, we use ``prover'' to refer to the party who seeks
to demonstrate compliance. Unless a prover self-reports compliance, this
is the party being inspected or monitored, and we also use those terms.
We use the term ``verifier'' to denote a second party which verifies
compliance. This could be an inspector, evaluator or auditor; we also
use these terms. These concepts, which originate in cryptography
(\citeproc{ref-Goldwasser1989}{Goldwasser et al. 1989}), are generally
consistent across the AI verification literature (e.g.,
\citeproc{ref-Shavit2023}{Shavit 2023}; \citeproc{ref-Harack2025}{Harack
et al. 2025}) and the arms control literature (e.g.,
\citeproc{ref-Glaser2014}{Glaser et al. 2014};
\citeproc{ref-Gallagher1997c}{Gallagher 1997b};
\citeproc{ref-Coe2020}{Coe and Vaynman 2020}).

\section{Method}\label{method}

What assumptions do existing proposals make about monitoring, judgement,
response and strategic context? We applied our framework to examine a
small selection of the literature on AI verification.

The object of our analysis is policy-oriented documents that propose or
describe a specific mechanism for verifying compliance with regulation
or an agreement on frontier AI. We set several scope conditions in order
to identify the subset of verification literature that would give best
analytical leverage. Our most important criterion is specificity,
meaning the verification mechanism is described in enough detail for us
to reasonably expect we can identify or infer answers to the questions
in our analytical framework. For example, a document calling generally
for international oversight is unlikely to provide answers on monitoring
(what a prover must reveal, and at what cost), while a document
describing on-site inspection procedures does. Next to specificity,
another key inclusion criterion is policy orientation: we want
literature which aims to be useful to policy makers. This includes
policy-oriented grey literature (report, white paper, working paper) or
academic work carrying clear policy recommendations, authored by an
institutionally recognised actor.\footnote{The search log in the supplementary material lists the
  fifteen institutions we searched. In brief, institutionally recognised actors include governments,
  international organisations, frontier AI companies, and institutions
  such as RAND, the Oxford Martin AI Governance Initiative, the Centre
  for the Governance of AI, the Center for Security and Emerging
  Technology.}

Our method consists of three steps. First, we assembled a candidate pool
of literature through web search, designed to include policy-oriented
documents that propose a specific verification mechanism for frontier
AI, published between January 2024 and September 2026, or earlier if
documents within that window cite them as a starting point. Second, we
sorted each candidate document into five categories according to what is
verified, ranked each by specificity, recency and uptake, and selected
twenty documents according to a rule that prioritised specificity while
using uptake and then recency to break ties. Third, we coded each
document according to our analytical framework. Each sub-question has a fixed set of categories. We also coded the
status of each sub-question: whether it is explicitly stated, implicit
in the design, placed outside the proposal's scope, or not addressed. 

We used AI systems at each step, with careful human review, particularly in
coding. For search, selection and coding, we used Claude Opus 5 (Anthropic). The following subsections describe each step in detail, including our AI use and how we checked the accuracy of the coding. We provide the prompts, search log, coding scheme, and checked coding table in the supplementary material. 

\textbf{Search}

For our web search, we used a Claude Code session running Claude Opus 5,
given the scope conditions described above and written instructions
including four routes to search in order: the publication pages of
fifteen recognised institutions; keyword queries of arXiv and SSRN;
citation chaining; and governments, international organisations and
companies, with targeted searches for the United States, the United
Kingdom and China. This yielded 62 hits, 45 of which were judged to be
in scope and one of which could not be retrieved. We discarded 16 hits for reasons including: specific to
military AI; general compute-governance framing; assessments, agendas
and critiques with no central mechanism; an opinion article and the Chip
Security Act.

The search turned up no qualifying document written by a
government;\footnote{The closest was one document co-authored by
  Singapore's AI Safety Institute with a research institute and a
  company (\citeproc{ref-Trask2026}{Trask et al. 2026}).} an
international organisation; frontier companies; China; the Global South
or an EU institution. Note that these are absences in the
English-language record, due to our scope.

In addition to the hits from the web search, we applied the same scope
conditions to a collection of 27 documents from our personal collections
and a search run for an early version of the paper. In total, we
identified 52 candidate in-scope documents.

\textbf{Selection}

In the next step, we selected 20 documents to analyse. We started a
fresh Claude Code session for this, so that the session would not
inherit the context of the search. The session was given a selection
rule and the 52 in-scope documents. It sorted these candidates into one
of five categories according to what is verified: compute infrastructure
(e.g., chips, cloud services, the supply chain); models and their use
(e.g., inference, training, evaluations); organisations (developers or
jurisdictions, through audit or certification); agreements (proposed
treaty and institutional designs); or multi-mechanism documents spanning
the other four.

It then ranked the candidate documents within these categories in order
to ensure balance across the five categories. Documents were ranked on
the following criteria: specificity of the mechanism (does the document
describe what is inspected, by whom, under what access), uptake
(citations by other documents in the pool, and any citation by a
government, an international body or an AI safety institute found during
the search), and recency. The selection rule then consisted of first
dropping insufficiently specific documents, then choosing the more
specific of two documents with substantively the same mechanism, and
breaking ties with uptake and then recency. Finally, the session
selected the top four documents in each category. The session flagged
close calls, which we reviewed and decided on.

It is important to emphasise that this is a purposive selection, aiming
for analytical leverage rather than representativeness. We do not aim to
generalise from this selection to the wider literature.

\textbf{Coding}

We operationalised our framework with one to three categorical
sub-questions per question, for a total of ten sub-questions.\footnote{With
  the exception of sub-question 1.1, disclosure: what the party must
  reveal and to whom. This is given a written summary.} Each coded value
is supported by a quotation from the document. In addition, for each
sub-question, we record the status: explicit, implicit, scoped out or
not addressed. This lets us distinguish between sub-questions the
document speaks to directly (explicit), and sub-questions we were able
to infer (implicit). When a sub-question is absent, we distinguish
between it being deliberately set aside (scoped out) and simply not
addressed. We use this additional variable to identify the documents
that explicitly answer a question, to be able to note when we infer the
answer, and to avoid characterising something as lacking when the
authors deliberately designate the sub-question as outside the scope of
the paper.

The coding was run with Claude Opus 5 through the API, one call per
document. Coding one document per call ensured that coding could not be
influenced by prior codings of other documents. We assessed reliability of automated coding by coding a batch of six documents a second time in an independent run. The two coding runs agree on category and status in 74 per cent of values. We also validated the automated coding manually, by having a person check every value against the quotation in the source and a holistic read of the entire document. During this validation and while working with the coded results, we revised 72 of the 180 coded values.

\section{Findings}\label{findings}

Table 2 shows descriptive information about the 20 documents in the
corpus.

\begin{longtable}[]{@{}
  >{\raggedright\arraybackslash}p{(\linewidth - 10\tabcolsep) * \real{0.2941}}
  >{\raggedright\arraybackslash}p{(\linewidth - 10\tabcolsep) * \real{0.2118}}
  >{\raggedright\arraybackslash}p{(\linewidth - 10\tabcolsep) * \real{0.1529}}
  >{\raggedright\arraybackslash}p{(\linewidth - 10\tabcolsep) * \real{0.1647}}
  >{\raggedright\arraybackslash}p{(\linewidth - 10\tabcolsep) * \real{0.0706}}
  >{\raggedright\arraybackslash}p{(\linewidth - 10\tabcolsep) * \real{0.1059}}@{}}
\caption{The corpus}\tabularnewline
\toprule\noalign{}
\begin{minipage}[b]{\linewidth}\raggedright
Document
\end{minipage} & \begin{minipage}[b]{\linewidth}\raggedright
Mechanism category
\end{minipage} & \begin{minipage}[b]{\linewidth}\raggedright
Governance level
\end{minipage} & \begin{minipage}[b]{\linewidth}\raggedright
Genre
\end{minipage} & \begin{minipage}[b]{\linewidth}\raggedright
Region
\end{minipage} & \begin{minipage}[b]{\linewidth}\raggedright
Publisher
\end{minipage} \\
\midrule\noalign{}
\endfirsthead
\toprule\noalign{}
\begin{minipage}[b]{\linewidth}\raggedright
Document
\end{minipage} & \begin{minipage}[b]{\linewidth}\raggedright
Mechanism category
\end{minipage} & \begin{minipage}[b]{\linewidth}\raggedright
Governance level
\end{minipage} & \begin{minipage}[b]{\linewidth}\raggedright
Genre
\end{minipage} & \begin{minipage}[b]{\linewidth}\raggedright
Region
\end{minipage} & \begin{minipage}[b]{\linewidth}\raggedright
Publisher
\end{minipage} \\
\midrule\noalign{}
\endhead
\bottomrule\noalign{}
\endlastfoot
\href{https://www.iaps.ai/s/Export-Auditors-as-Market-Powered-Export-Enforcement.pdf}{Aarne
\& Grunewald 2026} & Compute infrastructure & domestic & policy report &
US & institute \\
\href{https://www.iaps.ai/s/LocationVerificationforAIChips.pdf}{Brass \&
Aarne 2024} & Compute infrastructure & domestic & policy report & US &
institute \\
\href{https://arxiv.org/abs/2403.08501}{Heim et al.~2024} & Compute
infrastructure & domestic & policy report & UK & institute \\
\href{https://arxiv.org/abs/2303.11341}{Shavit 2023} & Compute
infrastructure & hybrid & technical paper & US & academia \\
\href{https://arxiv.org/abs/2502.05219}{Beers \& Toner 2025} & Models
and their use & agnostic & policy report & US & academia \\
\href{https://arxiv.org/abs/2606.00279}{Cankaya 2026} & Models and their
use & agnostic & technical paper & US & institute \\
\href{https://arxiv.org/abs/2606.05433}{Peigné-Lefebvre et al.~2026} &
Models and their use & agnostic & technical paper & EU & institute \\
\href{https://www.averi.org/ourwork/averi-pilot-report-the-worlds-first-double-blind-eval}{Trask
et al.~2026} & Models and their use & agnostic & technical paper & US &
institute \\
\href{https://arxiv.org/abs/2601.11699}{Brundage et al.~2026} &
Organisations & domestic & policy report & US & institute \\
\href{https://arxiv.org/abs/2404.02675}{Kolt et al.~2024} &
Organisations & domestic & policy report & other & academia \\
\href{https://www.rand.org/pubs/research_reports/RRA4159-1.html}{Mitch
et al.~2025} & Organisations & domestic & policy report & US &
institute \\
\href{https://cdn.governance.ai/International_Governance_of_Civilian_AI_OMS.pdf}{Trager
et al.~2023} & Organisations & hybrid & policy report & UK &
institute \\
\href{https://arxiv.org/abs/2506.15100}{Aarne \& Petrie 2025} &
Agreements & international & policy report & UK & institute \\
\href{https://arxiv.org/abs/2507.06379}{Belfield 2025} & Agreements &
hybrid & policy report & UK & academia \\
\href{https://arxiv.org/abs/2511.10783}{Scher et al.~2025} & Agreements
& international & draft treaty & US & institute \\
\href{https://arxiv.org/abs/2503.18956}{Scholefield et al.~2025} &
Agreements & hybrid & draft treaty & EU & institute \\
\href{https://arxiv.org/abs/2507.15916}{Baker et al.~2025} &
Multi-mechanism & international & review & US & institute \\
\href{https://aigi.ox.ac.uk/wp-content/uploads/2025/07/Verification_for_International_AI_Governance.pdf}{Harack
et al.~2025} & Multi-mechanism & international & review & UK &
academia \\
\href{https://arxiv.org/abs/2506.15867}{Scher \& Thiergart 2024} &
Multi-mechanism & international & review & US & institute \\
\href{https://arxiv.org/abs/2408.16074}{Wasil et al.~2024} &
Multi-mechanism & international & review & US & academia \\
\end{longtable}

Note: Totals: governance level domestic 6, international 6, hybrid 4,
agnostic 4; genre policy report 10, technical paper 4, review 4, draft
treaty 2; region US 12, UK 5, EU 2, other 1; publisher institute 14,
academia 6. The 20 documents were selected for balance on mechanism
category. The other characteristics follow from the selection and are
not balanced.

Figure 1 summarises the coding of the documents on nine sub-questions
and the status of each (the tenth sub-question, disclosure, has a
written summary rather than a coded value and is not shown in the
figure). We walk through this in the following sections. Due to the
small number of selected texts, and our purposive selection process, we
apply a purely qualitative analysis, and are careful not to draw
conclusions from frequencies. We also do not generalise beyond the
sample, but rather focus on characteristics of the texts in this group.

\begin{landscape}
\begin{figure}
\centering
\includegraphics[width=\linewidth]{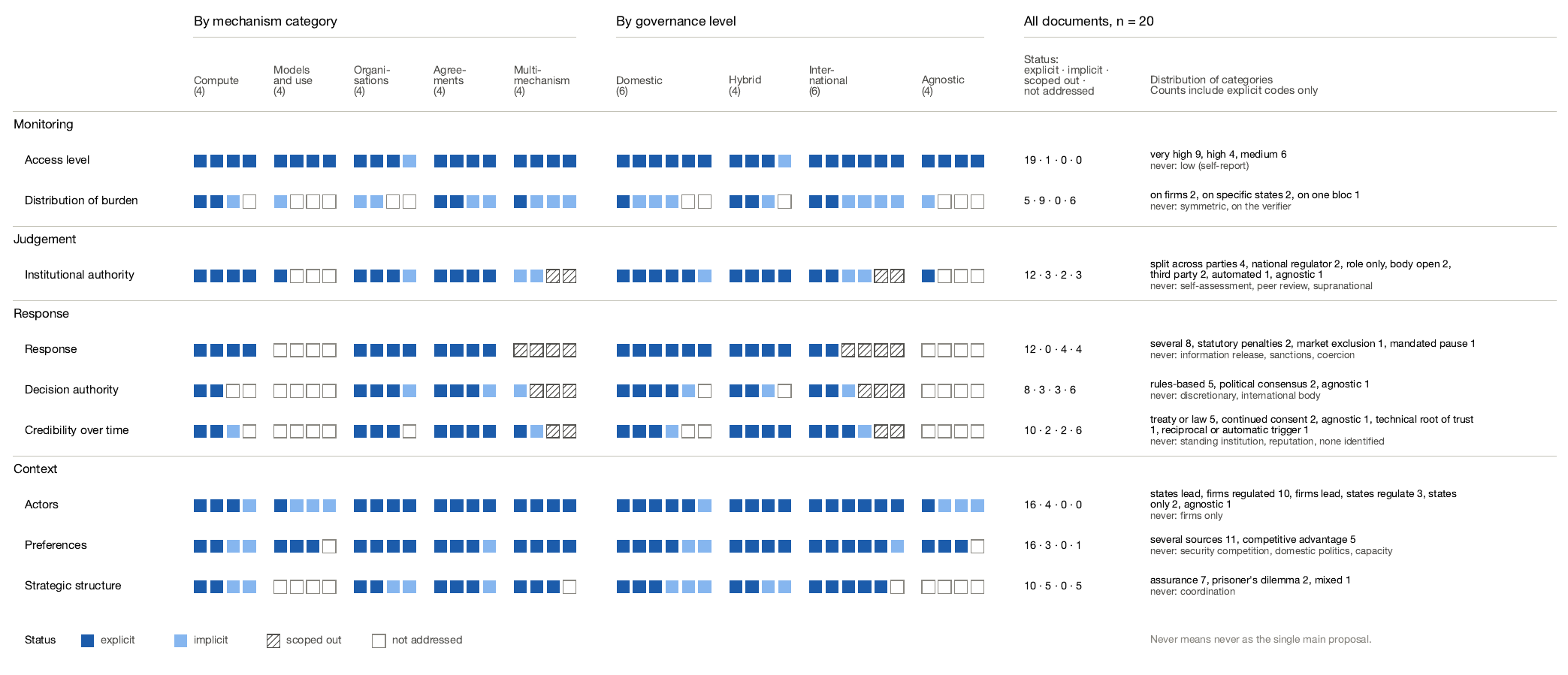}
\caption{Coverage: how each group of documents addresses each sub-question. The figure is drawn by code written with Claude Opus 5 and 5.5 (Anthropic).}
\end{figure}
\end{landscape}

\subsection{Monitoring}\label{monitoring}

Assumptions about monitoring are quite easy to discern. Each document
specifies what a prover (the party being verified) must disclose, who
receives the information, and what level of access this requires.

What must be disclosed can be grouped into main themes: chip location
and compute use (e.g., \citeproc{ref-Aarne2026}{Aarne and Grunewald
2026}; \citeproc{ref-Brass2024}{Brass and Aarne 2024};
\citeproc{ref-Heim2024a}{Heim et al. 2024};
\citeproc{ref-Wasil2024c}{Wasil et al. 2024}); records and proofs of
training or inference (e.g., \citeproc{ref-Cankaya2026}{Cankaya 2026};
\citeproc{ref-Harack2025}{Harack et al. 2025};
\citeproc{ref-Peigne-Lefebvre2026}{Peigné-Lefebvre et al. 2026};
\citeproc{ref-Shavit2023}{Shavit 2023}); access to prompts and answers
from evaluations, or to the models themselves
(\citeproc{ref-Beers2025}{Beers and Toner 2025};
\citeproc{ref-Scholefield2025}{Scholefield et al. 2025};
\citeproc{ref-Trask2026}{Trask et al. 2026}); information on
safety-critical practices such as deployment configurations, incidents
and risk reports (\citeproc{ref-Brundage2026}{Brundage et al. 2026};
\citeproc{ref-Kolt2024}{Kolt et al. 2024};
\citeproc{ref-Mitch2025}{Mitch et al. 2025}); evidence of compliance
with oversight standards (\citeproc{ref-Trager2023}{Trager et al.
2023}).\footnote{The documents coded to each category are listed in
  the coding table in the supplementary material.} The entity receiving the information is variously other
states or an international body (e.g., \citeproc{ref-Aarne2025}{Aarne
and Petrie 2025}; \citeproc{ref-Harack2025}{Harack et al. 2025};
\citeproc{ref-Scher2025}{Scher et al. 2025};
\citeproc{ref-Trager2023}{Trager et al. 2023}), a national government
(\citeproc{ref-Brass2024}{Brass and Aarne 2024};
\citeproc{ref-Kolt2024}{Kolt et al. 2024};
\citeproc{ref-Shavit2023}{Shavit 2023}), an intermediary that reports to
government (e.g., \citeproc{ref-Aarne2026}{Aarne and Grunewald 2026};
\citeproc{ref-Brundage2026}{Brundage et al. 2026};
\citeproc{ref-Heim2024a}{Heim et al. 2024};
\citeproc{ref-Scholefield2025}{Scholefield et al. 2025}) or an auditor
in a single evaluation (\citeproc{ref-Beers2025}{Beers and Toner 2025};
\citeproc{ref-Cankaya2026}{Cankaya 2026};
\citeproc{ref-Peigne-Lefebvre2026}{Peigné-Lefebvre et al. 2026};
\citeproc{ref-Trask2026}{Trask et al. 2026}).

Significantly, all mechanisms rely on a third party to receive the
information: no document proposes self-reporting or voluntary disclosure
alone. This reflects a general scepticism about relying on companies
``grading their own homework'' (\citeproc{ref-Brundage2026}{Brundage et
al. 2026, 3}). Further, the verification mechanisms described in the
documents can require very high levels of access.\footnote{We coded this
  sub-question to capture the highest level of access the document proposes
  or requires; Brundage et al. (\citeproc{ref-Brundage2026}{2026})
  describes access requirements at different assurance levels and
  recommends the lowest level as a baseline for frontier AI generally,
  and the second for the most advanced developers
  (\citeproc{ref-Brundage2026}{Brundage et al. 2026, 2}).}

At minimum, verification requires third-party auditing or remote
monitoring, for example to check a company's safety and security
practices, or prove chip location (e.g., \citeproc{ref-Beers2025}{Beers
and Toner 2025}; \citeproc{ref-Brass2024}{Brass and Aarne 2024};
\citeproc{ref-Heim2024a}{Heim et al. 2024};
\citeproc{ref-Trask2026}{Trask et al. 2026};
\citeproc{ref-Brundage2026}{Brundage et al. 2026}). This is a
substantive level of exposure since, for example, it can involve access
by a third party to non-public information such as model internals
(\citeproc{ref-Brundage2026}{Brundage et al. 2026}) and the exact
deployed weights (\citeproc{ref-Cankaya2026}{Cankaya 2026, 7}), or the
monitoring of large workloads (\citeproc{ref-Heim2024a}{Heim et al.
2024, 9}). Other verification mechanisms would need on-site inspections
(\citeproc{ref-Aarne2026}{Aarne and Grunewald 2026};
\citeproc{ref-Belfield2025}{Belfield 2025};
\citeproc{ref-Mitch2025}{Mitch et al. 2025};
\citeproc{ref-Scholefield2025}{Scholefield et al. 2025}), which have
historically raised concerns about privacy and sovereignty, and blocked
or stalled international arms control agreements
(\citeproc{ref-Belfield2025}{Belfield 2025, 15};
\citeproc{ref-Wasil2024c}{Wasil et al. 2024, 3}). Further, it is not
uncommon for verification to involve continuous observation or embedded
hardware, such as monitoring on or attached to chips (e.g.,
\citeproc{ref-Aarne2025}{Aarne and Petrie 2025};
\citeproc{ref-Baker2025}{Baker et al. 2025};
\citeproc{ref-Shavit2023}{Shavit 2023}; \citeproc{ref-Wasil2024c}{Wasil
et al. 2024}); security cameras in data centres
(\citeproc{ref-Scher2024}{Scher and Thiergart 2024}); tamper-evident
logging and hardware attestation (\citeproc{ref-Brundage2026}{Brundage
et al. 2026}); verification hardware installed in data centres
(\citeproc{ref-Harack2025}{Harack et al. 2025};
\citeproc{ref-Peigne-Lefebvre2026}{Peigné-Lefebvre et al. 2026}); or
inspectors with ongoing physical access (\citeproc{ref-Scher2025}{Scher
et al. 2025}). Every document in which the verification mechanism
operates at the international level requires this very high level of
access.

Despite demanding high levels of access, several mechanisms are designed
to minimise concerns about security, privacy and intellectual property,
including privacy-preserving techniques to ensure the verifier learns a
compliance determination without the prover revealing the underlying
model or data (e.g., \citeproc{ref-Harack2025}{Harack et al. 2025};
\citeproc{ref-Peigne-Lefebvre2026}{Peigné-Lefebvre et al. 2026};
\citeproc{ref-Shavit2023}{Shavit 2023}; \citeproc{ref-Trask2026}{Trask
et al. 2026}; \citeproc{ref-Brundage2026}{Brundage et al. 2026};
\citeproc{ref-Beers2025}{Beers and Toner 2025}). For example,
Peigné-Lefebvre et al.~require physical access to data centres and the
observation of training runs through a network tap, but the auditor
receives only zero-knowledge proofs, which keeps the training
architecture confidential
(\citeproc{ref-Peigne-Lefebvre2026}{Peigné-Lefebvre et al. 2026, 1, 5}).
Measures like this adjust how much is revealed and to whom, within the
level of intrusiveness implied by the means of access.

The distribution of verification costs across parties is mostly implicit
in where the operational costs land: for the most part on
compute-providing firms in domestic proposals
(\citeproc{ref-Aarne2026}{Aarne and Grunewald 2026};
\citeproc{ref-Brundage2026}{Brundage et al. 2026};
\citeproc{ref-Heim2024a}{Heim et al. 2024};
\citeproc{ref-Mitch2025}{Mitch et al. 2025}), and in international
proposals on the specific states with the capacity to train frontier AI
models (e.g., \citeproc{ref-Baker2025}{Baker et al. 2025};
\citeproc{ref-Harack2025}{Harack et al. 2025};
\citeproc{ref-Scher2025}{Scher et al. 2025};
\citeproc{ref-Wasil2024c}{Wasil et al. 2024}). In no document are costs
shared.

\subsection{Judgement}\label{judgement}

On this question of the framework, the documents in our sample are less
specific and some do not provide clear answers.

When it comes to the question of what institutional authority interprets
the information disclosed, no document relies on self-assessment, peer
review or a supranational authority. Beyond this, the corpus is highly
divided. Several different alternative actors are suggested: an
independent third party (\citeproc{ref-Belfield2025}{Belfield 2025};
\citeproc{ref-Scholefield2025}{Scholefield et al. 2025};
\citeproc{ref-Scher2024}{Scher and Thiergart 2024};
\citeproc{ref-Wasil2024c}{Wasil et al. 2024}) or a national regulator
(\citeproc{ref-Aarne2026}{Aarne and Grunewald 2026};
\citeproc{ref-Heim2024a}{Heim et al. 2024}; \citeproc{ref-Kolt2024}{Kolt
et al. 2024}). Some suggest splitting across several parties
(\citeproc{ref-Aarne2025}{Aarne and Petrie 2025};
\citeproc{ref-Brundage2026}{Brundage et al. 2026};
\citeproc{ref-Scher2025}{Scher et al. 2025};
\citeproc{ref-Trager2023}{Trager et al. 2023}). Mitch et al.~set out
options with different bodies and do not choose between them
(\citeproc{ref-Mitch2025}{Mitch et al. 2025, 26}). Several texts do not
name an institution. Two state that this lies outside their scope
(\citeproc{ref-Harack2025}{Harack et al. 2025, 87--88};
\citeproc{ref-Baker2025}{Baker et al. 2025, 33}). Harack et al.
(\citeproc{ref-Harack2025}{2025}) deliberately do not take a stance on
political questions related to institutional design, form and whether an
international institution is desirable. Two documents name the role of
the verifier but leave open which body would fill it
(\citeproc{ref-Brass2024}{Brass and Aarne 2024, 36};
\citeproc{ref-Shavit2023}{Shavit 2023, 4}). One lets a protocol return a
pass or fail result in place of an interpreter
(\citeproc{ref-Cankaya2026}{Cankaya 2026, 2}). Three do not address the
question (\citeproc{ref-Beers2025}{Beers and Toner 2025};
\citeproc{ref-Peigne-Lefebvre2026}{Peigné-Lefebvre et al. 2026};
\citeproc{ref-Trask2026}{Trask et al. 2026}). Together with Cankaya, these are the four papers in the ``models and their use'' category,
none of which names an institution to judge compliance or addresses
response.

\subsection{Response}\label{response}

The articulation of assumptions about response varies across the
document categories. All four papers in the ``models and their use''
category (\citeproc{ref-Trask2026}{Trask et al. 2026};
\citeproc{ref-Peigne-Lefebvre2026}{Peigné-Lefebvre et al. 2026};
\citeproc{ref-Cankaya2026}{Cankaya 2026}; \citeproc{ref-Beers2025}{Beers
and Toner 2025}) are coded not addressed on all three response
sub-questions. These are the most technical papers, so it is not
surprising they do not reach farther into governance. Documents in the
``agreements'' category, in contrast, all engage with all three response
sub-questions. The only texts which deliberately delineate response as
out of scope are multi-mechanism documents, which span agreements,
models and their use, compute infrastructure and organisations, and are
all on the international governance level (e.g.,
\citeproc{ref-Scher2024}{Scher and Thiergart 2024, 11};
\citeproc{ref-Wasil2024c}{Wasil et al. 2024, 10};
\citeproc{ref-Harack2025}{Harack et al. 2025, 74}).

Yet, the texts are not silent on enforcement. Many give examples of
various possible enforceable consequences, such as export controls,
sanctions, fines, the withdrawal of benefits, additional monitoring,
relinquishing hardware, and civil or criminal penalties on the domestic
level (\citeproc{ref-Baker2025}{Baker et al. 2025};
\citeproc{ref-Aarne2025}{Aarne and Petrie 2025};
\citeproc{ref-Aarne2026}{Aarne and Grunewald 2026};
\citeproc{ref-Scher2025}{Scher et al. 2025};
\citeproc{ref-Shavit2023}{Shavit 2023}). Some enforcement mechanisms are
afforded by the verification technology itself, such as ``region
locking'' where the chip is disabled or limited automatically if its
location cannot be verified (\citeproc{ref-Brass2024}{Brass and Aarne
2024, 9}; \citeproc{ref-Harack2025}{Harack et al. 2025, 74}). On the
more extreme end, military actions, such as cyber operations to sabotage
AI development and kinetic attacks to disable or destroy AI hardware
(\citeproc{ref-Harack2025}{Harack et al. 2025};
\citeproc{ref-Baker2025}{Baker et al. 2025};
\citeproc{ref-Scher2025}{Scher et al. 2025}), and mandated pauses on
frontier model development or training runs are mentioned as possible
consequences (\citeproc{ref-Belfield2025}{Belfield 2025};
\citeproc{ref-Scholefield2025}{Scholefield et al. 2025};
\citeproc{ref-Heim2024a}{Heim et al. 2024, 33}).

Half of the documents provide suggestions on the process by which
responses would be decided: determinations based on prior rules or
existing standards (\citeproc{ref-Brundage2026}{Brundage et al. 2026};
\citeproc{ref-Kolt2024}{Kolt et al. 2024}; \citeproc{ref-Heim2024a}{Heim
et al. 2024}; \citeproc{ref-Aarne2026}{Aarne and Grunewald 2026};
\citeproc{ref-Scholefield2025}{Scholefield et al. 2025};
\citeproc{ref-Trager2023}{Trager et al. 2023}), automatic requirements
with hardware triggers (\citeproc{ref-Harack2025}{Harack et al. 2025}),
and political consensus among parties
(\citeproc{ref-Belfield2025}{Belfield 2025};
\citeproc{ref-Scher2025}{Scher et al. 2025};
\citeproc{ref-Aarne2025}{Aarne and Petrie 2025}). Domestic verification
mechanisms mostly rely on prior rules; of the three international
documents that address the question, two rely on political consensus.

Perhaps the most forward-looking aspect of response, which is also
farthest away from the question of detection, is what ensures
enforcement will occur, and what makes the prospect of consequences for
non-compliance credible. Four perspectives emerge here. In verification
mechanisms which rely on existing domestic rules or a treaty, this
framework binds actors in a commitment (\citeproc{ref-Kolt2024}{Kolt et
al. 2024}; \citeproc{ref-Aarne2026}{Aarne and Grunewald 2026};
\citeproc{ref-Heim2024a}{Heim et al. 2024};
\citeproc{ref-Scher2025}{Scher et al. 2025};
\citeproc{ref-Scholefield2025}{Scholefield et al. 2025};
\citeproc{ref-Trager2023}{Trager et al. 2023}). Other texts imply that a
deterrence mechanism serves this function: the costs of defection ensure
actors don't defect, so consequences do not need to be enforced at the
moment of violation (\citeproc{ref-Harack2025}{Harack et al. 2025};
\citeproc{ref-Baker2025}{Baker et al. 2025, 18}). For example, Harack et
al. (\citeproc{ref-Harack2025}{2025}) suggest ways the prover can
increase the credibility of its commitments: one of these is exit costs
in the form of risking the loss of compute held in neutral data centres
(\citeproc{ref-Harack2025}{Harack et al. 2025, 85}). A third perspective
relies on political will, without an explicit mechanism to guarantee
enforcement; continuous participation by the prover and mutual
self-interest (\citeproc{ref-Shavit2023}{Shavit 2023, 14--15}) or
continued US bipartisan support for export controls
(\citeproc{ref-Belfield2025}{Belfield 2025, 19}). A fourth perspective
removes the political variable at the moment of enforcement; the process
is automatic. In Aarne and Petrie's hardware-based verification
mechanism, the chip itself could enforce the rules, for example by
refusing to run computations which train models above the compute
threshold (\citeproc{ref-Aarne2025}{Aarne and Petrie 2025, 36}). This
stops the violation from occurring, so there is no need for political
judgement at the time of violation.

\subsection{Strategic context}\label{strategic-context}

Some assumptions about strategic context are apparent. Most proposals
centre on states as the primary actors who must cooperate with
verification in order for the mechanism to function, together with firms
as objects of regulation within state jurisdictions
(\citeproc{ref-Aarne2025}{Aarne and Petrie 2025};
\citeproc{ref-Aarne2026}{Aarne and Grunewald 2026};
\citeproc{ref-Baker2025}{Baker et al. 2025};
\citeproc{ref-Beers2025}{Beers and Toner 2025};
\citeproc{ref-Belfield2025}{Belfield 2025};
\citeproc{ref-Brass2024}{Brass and Aarne 2024};
\citeproc{ref-Cankaya2026}{Cankaya 2026}; \citeproc{ref-Scher2024}{Scher
and Thiergart 2024}; \citeproc{ref-Scher2025}{Scher et al. 2025};
\citeproc{ref-Scholefield2025}{Scholefield et al. 2025};
\citeproc{ref-Shavit2023}{Shavit 2023}; \citeproc{ref-Wasil2024c}{Wasil
et al. 2024}). Only a few proposals focused on the domestic level name
firms as the primary actors, together with states as regulators
(\citeproc{ref-Brundage2026}{Brundage et al. 2026};
\citeproc{ref-Heim2024a}{Heim et al. 2024}; \citeproc{ref-Kolt2024}{Kolt
et al. 2024}).

The second aspect of the cooperation problem, what motivates actors to
engage in the undesired behaviour, is generally expressed in the
underlying motivation the text gives for verification; the reasons an
agreement would require the proposed mechanism or verification in
general (e.g., \citeproc{ref-Cankaya2026}{Cankaya 2026, 1};
\citeproc{ref-Harack2025}{Harack et al. 2025, 7};
\citeproc{ref-Baker2025}{Baker et al. 2025, 2};
\citeproc{ref-Brundage2026}{Brundage et al. 2026, 54}). Most name
several reasons, but these cluster clearly around competition for
commercial or security advantage; race dynamics which create incentives
to de-prioritise regulation and risk-mitigation
(\citeproc{ref-Baker2025}{Baker et al. 2025};
\citeproc{ref-Beers2025}{Beers and Toner 2025};
\citeproc{ref-Belfield2025}{Belfield 2025};
\citeproc{ref-Brundage2026}{Brundage et al. 2026};
\citeproc{ref-Shavit2023}{Shavit 2023}; \citeproc{ref-Trager2023}{Trager
et al. 2023}; \citeproc{ref-Wasil2024c}{Wasil et al. 2024};
\citeproc{ref-Aarne2026}{Aarne and Grunewald 2026}). Who must cooperate,
and why they might not, are stated in every document but one.

The documents also give depictions of the strategic structure: the
specific reason actors would defect in the absence of verification. A
few name games such as the prisoner's dilemma
(\citeproc{ref-Harack2025}{Harack et al. 2025, 7, 27}) or stag hunt
(\citeproc{ref-Aarne2025}{Aarne and Petrie 2025, 54}). Even without
naming dilemmas, others quite explicitly reflect assurance, prisoner's
dilemma, suasion and mixed structures, mostly assurance. Across these
articulations there is an emphasis on non-compliance as a strategic
choice; no text names domestic political constraints, capacity
limitations, or a simple coordination problem as the only reason for
non-compliance. The exception is papers in the ``models and their use''
category, and Wasil et al. (\citeproc{ref-Wasil2024c}{2024}); these do
not contain any depiction of the strategic structure, although all but
\citeproc{ref-Cankaya2026}{Cankaya (2026)} describe the more general cooperation problem.

We do not see a clear connection between specific cooperation problems
and specific verification mechanisms. We expect different strategic
structures to have implications for what verification must do. In
particular, addressing a prisoner's dilemma, in which each party
benefits from defection no matter what other parties choose, requires
verification robust enough to detect and deter defection. Yet there is
no clear pattern across strategic structure and the level of access
required. There is a more central strategic assumption, which is that of
a ``covert adversary'': each party has incentives to exploit gaps in
verification, and will, if it can do so undetected
(\citeproc{ref-Cankaya2026}{Cankaya 2026, 1};
\citeproc{ref-Peigne-Lefebvre2026}{Peigné-Lefebvre et al. 2026, 5};
\citeproc{ref-Wasil2024c}{Wasil et al. 2024, 5};
\citeproc{ref-Aarne2026}{Aarne and Grunewald 2026, 6};
\citeproc{ref-Brass2024}{Brass and Aarne 2024, 3};
\citeproc{ref-Baker2025}{Baker et al. 2025, 17}).\footnote{We did not
  systematically code for a covert adversary assumption; this is an
  exploratory finding.} This assumption does not specify why parties
would cheat in the absence of verification; but it does inform the
design of verification to ensure a high likelihood of detecting
cheating.

It is important to note that our findings are partly a function of our
selection process and the twenty documents we included. We selected
documents on the basis of specificity on the verification mechanism, so
it follows that every document specifies disclosure and access. Our
selection may also bias against detailed descriptions of judgement and
response. We checked whether this is the case by coding seven additional
documents centred on authority and enforcement which were found in the
search but not included in the corpus. These
documents do not differ in how often they answer the judgement and
response sub-questions. However, they differ in content on these
sub-questions. We acknowledge that a different purposive selection would
likely change our findings.

\section{Conclusion}\label{conclusion}

Although the AI governance literature on verification has tended to
focus on technical aspects, the documents we examined do convey
assumptions about the political aspects; most clearly when it comes to
monitoring, and to a lesser extent on judgement, response and strategic
context.

First, the documents imply medium-to-high levels of access are needed.
This tends to be technically determined, i.e., a function of what
technology can feasibly measure and what level of access is needed to
measure it. Similarly, the level of intrusiveness depends on what
privacy-preserving techniques can protect
(\citeproc{ref-Trask2026}{Trask et al. 2026},
\citeproc{ref-Trask2020}{2020};
\citeproc{ref-Peigne-Lefebvre2026}{Peigné-Lefebvre et al. 2026};
\citeproc{ref-Beers2025}{Beers and Toner 2025}). Instead adopting the
perspective that access is politically determined, a few key questions
arise: what level of intrusiveness are states and AI companies willing
to tolerate, and what moves this tolerance?

Some insights into these questions could be drawn from the literature on
arms control, where the idea that access comes with costs is
well-developed (e.g., \citeproc{ref-Coe2020}{Coe and Vaynman 2020};
\citeproc{ref-Vaynman2026}{Vaynman 2026},
\citeproc{ref-Vaynman2021}{2021};
\citeproc{ref-Gallagher1997b}{Gallagher 1997a};
\citeproc{ref-Krass1985}{Krass 1985}). In addition to material costs
from monitoring, which are higher for more intrusive modes such as
inspections in comparison to self-reporting, access can create costs by
revealing vulnerabilities or sensitive information
(\citeproc{ref-Coe2020}{Coe and Vaynman 2020};
\citeproc{ref-Vaynman2026}{Vaynman 2026}). The arms control literature
identifies some mechanisms to ease costs, such as specificity and
openness regarding monitoring methods
(\citeproc{ref-Vaynman2021}{Vaynman 2021, 36}). Techniques from nuclear
arms control have also been proposed for privacy-preserving technology
for AI verification, such as zero-knowledge proofs developed for nuclear
warhead verification (\citeproc{ref-Glaser2014}{Glaser et al. 2014};
\citeproc{ref-Harack2025}{Harack et al. 2025, 121}). Outside technology,
Vaynman (\citeproc{ref-Vaynman2026}{2026}) argues that domestic
political factors can make states more willing to accept extensive
monitoring: volatility in a rival state's political conditions creates
uncertainty about whether that state will continue to cooperate.

However, it is important to note that the dilemmas introduced by a need
for deep access in AI verification are not always the same as the
transparency-security dilemma in arms control. For example, Trask et al.
(\citeproc{ref-Trask2020}{2020, 2}) describe a ``copy problem'', drawing
on Nissenbaum, which more generally concerns privacy and information
sharing in the digital age. Trask et al.
(\citeproc{ref-Trask2026}{2026}) address a ``dual confidentiality
dilemma'' in which it is also important to prevent the prover from
observing the verifiers' tests. Thus, understanding what can incentivise
high levels of access requires first specifying the nature of the access
dilemma, and likely drawing on other domains.

A second conclusion is that the literature describes a range of options
for what institutional body or authority could adjudicate the findings
from verification, without taking a clear stance on the preferred
option. This has a parallel in the broader AI governance literature,
which proposes a range of institutional models, or depicts governance as
a regime complex in which many structures interact (e.g.,
\citeproc{ref-Maas2023c}{Maas and Villalobos 2023};
\citeproc{ref-Ho2023}{Ho et al. 2023};
\citeproc{ref-Tallberg2023}{Tallberg et al. 2023};
\citeproc{ref-Cihon2020}{Cihon et al. 2020};
\citeproc{ref-Geith2026b}{Geith et al. 2026}). This leaves several open
questions on the form and function of a verification institution or body
carrying out adjudication functions. What verifier institution or agency
would parties trust to decide whether a rule or commitment has been
violated? Does this party need to be read as neutral across geopolitical
blocs? Who funds the verifier and ensures the verifier is independent?
What makes a commitment to enforce consequences for non-compliance
credible? This latter question is relevant even when the verification
technology itself automatically enforces consequences--what makes states
mutually agree to tie their hands via hardware?

The broader AI governance literature offers some starting points for
these questions, since many institutions proposed for AI governance
include a verification regime or function. However, even here, the
tensions, dilemmas and tradeoffs are named rather than resolved. For
example, Ho et al.~note that ``it will be highly difficult to implement
adequate monitoring across major geopolitical divides'', even if the
safety of advanced systems could be a shared interest of major powers
(\citeproc{ref-Ho2023}{Ho et al. 2023, 6}). Cihon et al.~identify a
related tension in the choice between a centralised and a fragmented
regime: a centralised body may deter forum shopping and coordinate
policy, but it is difficult to pair deep rules with adequate
participation (\citeproc{ref-Cihon2020}{Cihon et al. 2020}). Proposals
that address independence look to the IPCC model, with its ``scientific
(and geopolitical) independence'', or to mandates insulated from
election cycles (\citeproc{ref-Maas2023c}{Maas and Villalobos 2023, 15,
23}). Finally, in a regime complex without a clear hierarchy, it is an
open question which body's findings would carry authority, and on what
grounds (\citeproc{ref-Tallberg2023}{Tallberg et al. 2023, 9, 16}).

Third, when it comes to strategic context, the cooperation problems most
commonly named or described correspond to assurance and the prisoner's
dilemma. But we did not find a clear connection between the cooperation
problem a document describes and the specific mechanism it proposes.
Rather, there is a more evident underlying assumption that
non-compliance is strategic, which motivates verification in general,
but not the specific mechanism put forward in the document. Different
cooperation problems place different demands on verification, calling
for more theoretically-guided research on what verification must
accomplish. For example: what is the minimal level of monitoring and
access required for assurance, compared to a prisoner's dilemma?

This returns to Krass's question on verification in arms control: ``How
much is enough?'' (\citeproc{ref-Krass1985}{Krass 1985}), which is also
at the heart of ``the politics of verification''
(\citeproc{ref-Krass1985}{Krass 1985}, ch.~3;
\citeproc{ref-Gallagher1997c}{Gallagher 1997b}). Gallagher suggests the
answer depends on the stakes of the agreement, and the level of distrust
among actors. Distrust in turn depends on actors' perceptions of each
other, and uncertainty about each other's intentions to keep cooperating
(\citeproc{ref-Vaynman2026}{Vaynman 2026}). Yet, it is also
well-established in the high-stakes context of nuclear arms control,
that verification does not need to be perfect
(\citeproc{ref-Gallagher1997c}{Gallagher 1997b, 163};
\citeproc{ref-Meyer1984}{Meyer 1984, 119}). Whether the same holds for
AI is an open question, but worth asking.

Throughout this paper, we have approached the topic of AI governance through the lens of arms control, international cooperation and institutional design. This raises questions of its own (\citeproc{ref-Hatz2025}{Hatz 2026}). Theories and concepts in these literatures were conventionally developed to analyse relationships and cooperation between states. This may imply some tension with the case of frontier AI, where the most highly developed capabilities are presently held by private corporations. As long as agreements on AI remain interstate, verification will therefore depend on states' willingness and capacity to monitor firms within their borders. This means that governance and verification of frontier AI link international and domestic levels in ways that conventional, interstate arms control has rarely had to consider, at least not to the same degree. Adapting existing concepts to these conditions is an important task for future research.

\section*{Acknowledgements}\label{acknowledgements}
\addcontentsline{toc}{section}{Acknowledgements}

We thank Daan van de Rijzen for excellent research assistance. For feedback on earlier versions, we thank the participants of the Politics of Verification workshop (April 2026) and the research
seminar at the Department of Peace and Conflict Research (October 2026). This work was supported by the Wallenberg AI, Autonomous Systems and Software Program – Humanity and Society (WASP-HS).

\section*{Declaration of generative AI use}\label{declaration-of-generative-ai-use}
\addcontentsline{toc}{section}{Declaration of generative AI use}

We used Claude Opus 5 and Claude Opus 5.5 (Anthropic), through Claude Code and the Anthropic API, in the search, selection and coding of documents, to prepare tables and figures, and for citation checks, copy-editing and consultation. The text of this manuscript is our own writing. The supplementary material includes research records written by Claude: the prompts used for search, selection and coding, the coding scheme and the search log. We also include the coding table, which includes a mix of Claude- and human-written coded values and comments. We have confirmed the originality and accuracy of the content, have checked the terms of use of the tools and confirm their suitability for publication. We take full responsibility for the integrity of the whole content, including references cited.

\section*{References}\label{references}
\addcontentsline{toc}{section}{References}

\protect\phantomsection\label{refs}

\end{document}